\documentclass[twocolumn]{aastex701}
\usepackage[horizontal=false,skipempty=true]{credits}

\usepackage{amsmath}	
\usepackage{amssymb}	
\usepackage{booktabs}
\usepackage{lipsum}
\usepackage[T1]{fontenc}
\usepackage{graphicx}	

\usepackage{newtxtext,newtxmath,xcolor}
\usepackage{orcidlink}
\usepackage{natbib}

\let\tablenum\relax
\usepackage{siunitx}
\usepackage{tikz}
\usepackage{float}

\begin{document}

\title[Stability of Standing Accretion Shocks]{A Fundamental Limit on the Adiabatic Index in Standing Accretion Shocks \\ and The Near-Critical Nature of Core-Collapse Supernovae}

\author[0000-0003-2377-9574]{Todd A. Thompson}\email{thompson.1847@osu.edu}
\affiliation{Department of Astronomy, The Ohio State University, 140 West 18th Avenue, Columbus, OH, 43210, USA}
\affiliation{Center for Cosmology and Astroparticle Physics, The Ohio State University, 191 W. Woodruff Avenue, Columbus, OH, 43210, USA}
\affiliation{Department of Physics, The Ohio State University, 191 W. Woodruff Avenue, Columbus, Ohio, 43210, USA}

\author[0000-0003-3765-6401]{Eric R.\ Coughlin}\email{ecoughli@syr.edu}
\affiliation{Department of Physics, Syracuse University, Syracuse, NY 13244, USA}

\author[0000-0002-9619-7615]{Matthias J.\ Raives}\email{}
\affiliation{Carnegie Observatories, Pasadena, California, USA}

    \begin{abstract}
         We consider the problem of time-steady spherical free-fall onto a shockwave that bounds a subsonic accretion flow. This configuration appears immediately after massive-star core collapse and other astrophysical systems, including protostar formation. Taking the post-shock sound speed $c_s$ as a free parameter, the ``antesonic" condition limits the regime of stable accretion to $c_s^2/v_\mathrm{esc}^2\leq3\gamma/16$, where $v_\mathrm{esc}$ is the escape velocity at the shock and $\gamma$ is the adiabatic index. Above this limit, the time-steady Euler equations and the shock jump conditions cannot be simultaneously satisfied, and the system dynamically transitions to a thermal outflow. Here we consider the importance of shock heating. As the free-falling gas passes through the shockwave, it is heated to $c_s^2/v_{\rm esc}^2=2\gamma(\gamma-1)/(\gamma+1)^2$. For $\gamma=4/3$, as relevant for the supernova problem, $c_s/v_{\rm esc}$ from shock heating ($\sqrt{8/49}$) is less than, but close to, the antesonic limit ($\sqrt{1/4}$), with a ratio of $2^{5/2}/7\simeq0.808$. Nuclear dissociation stabilizes the shock, lowering this ratio to about $0.60$. This model problem provides an explanation for why supernovae are near-critical: shock heating alone is close to, but below, the requirement for explosion. We hypothesize that this is why relatively modest changes to the simulation physics can produce explosions from otherwise non-exploding models. Further, we show that for $\gamma=5/3$ shock heating alone brings $c_s^2/v_{\rm esc}^2$ to the antesonic limit ($c_s^2/v_{\rm esc}^2=5/16$). This suggests that it is impossible to maintain a time-steady accretion shock when $\gamma\ge5/3$, with potential implications for many systems. We verify this conclusion with a global stability analysis and hydrodynamical simulations.  
         
    \end{abstract}

    \section{Introduction}
    
    \setcounter{footnote}{0}
    
        When the iron core of a massive star collapses to nuclear density, it rebounds off the hard core repulsion of the strong nuclear force and drives a shockwave into the free-falling envelope. The shock's outward progress stalls as a result of neutrino losses, dissociation of nuclei, and the ram pressure of the infalling material. A quasi-steady state 
        emerges, where the newly formed proto-neutron star is surrounded by a sub-sonic accretion flow, bounded by a stand-off accretion shock. The system sits in this configuration while the core accretes, increasing the proto-neutron star mass until a critical condition is reached that drives explosion. Neutrino heating, turbulence in the post- and pre-shock media, and changes in the mass accretion rate produced by compositional interfaces in the progenitor may all combine to produce explosions (for recent reviews, see \citealt{Burrows2021,Janka2025}). Explosion may also fail, leading to black hole formation (e.g., \citealt{Timmes1996,Fryer1999,Heger2003,Ugliano2012,OConnor2011,Pejcha2015,Burrows2025}). Similar shock-bounded accretion flows        also arise in models of planet formation (e.g., \citealt{Marleau2017,Chen2019,Bailey2026a,Bailey2026b}), star formation and YSO accretion (e.g., \citealt{Sacco2008}), compact object accretion (e.g., \citealt{Langer1981}), and as halos accrete from the intergalactic medium (e.g., \citealt{Birnboim2003,Faucher-Giguere2023,Goldner2026}). 
    
        In the supernova context, the time-steady accretion problem was explored by \cite{Burrows1993}, who showed that there is a critical neutrino luminosity above which there is no steady-state accretion solution (see  also \citealt{Yamasaki2005,Yamasaki2007,Gabay2015,Gogilashvili2022,Pochik2025}).  Explorations of the critical condition for explosion were also pursued in two- and three-dimensional simulations (e.g., \citealt{Murphy2008,Nordhaus2010,Couch2013,Couch2015a,Fernandez2015}), and with a focus on nuclear dissociation by  \cite{Fernandez2009a,Fernandez2009b}.
        
        \cite{Pejcha2012} argued that the physical origin of the critical luminosity is fundamentally connected to a maximum, critical value of the post-shock sound speed. For the idealized model problem of pressure-less free-fall onto a standoff accretion shock where the post-shock medium is assumed to be isothermal with a specified sound speed $c_T$, \cite{Pejcha2012} showed that there is a critical value of
        \begin{equation}
        \xi_T\equiv \frac{c_T^2}{v_{\rm esc}^2}=\frac{3}{16}
        \label{xit}
        \end{equation}
        at the shock radius. For $c_T$ that exceed this value, 
        it 
        is impossible to simultaneously satisfy the strong shock jump conditions and the time-steady Euler equation. \cite{Pejcha2012} called this the ``antesonic" condition because it is reached before the condition for the sonic point in the classic Parker isothermal wind ($c_T^2/v_{\rm esc}^2=1/4$ at the sonic radius). They further showed that the antesonic condition explains the behavior of the more complete \cite{Burrows1993} problem with neutrino heating/cooling and a realistic equation of state, developed an analytic model for its dependencies, and showed that the antesonic condition is not identical to the often-used criterion that the advection timescale in the heating region is longer than the heating timescale \citep{Janka2001,Thompson_Murray2001,Thompson2005,Pochik2025}.
        
        Confirming numerical calculations by \cite{Pejcha2012},  \cite{Raives2018} showed analytically that, for a post-shock equation of state of the form $P\propto\rho^\gamma$, the critical condition for explosion generalizes to 
        \begin{equation}
        \xi_{\rm ante}\equiv\frac{c_s^2}{v_{\rm esc}^2}=\frac{3}{16}\gamma 
        \label{eq:antepoly}
        \end{equation}
        at the shock. Using time-dependent simulations, for values of the ``antesonic ratio" above this limit, \cite{Raives2018} showed that the system undergoes a time-dependent transition to a thermal Parker wind. 
                
        \cite{Raives2021} extended this line of inquiry to flows with rotation and turbulence, showing that turbulent pressure in the post-shock flow decreases the critical thermal sound speed required for explosion. For turbulent Mach numbers of order unity, which are realized in multi-dimensional supernova simulations, they found a $10-40$\% reduction in the critical value of $c_T^2/v_{\rm esc}^2$ relative to $\xi_T=3/16$ for an isothermal post-shock medium. The schematic form of the critical condition with turbulence is 
        \begin{equation}
        \xi_{\rm turb}=\frac{c_T^2}{v_{\rm esc}^2}=\frac{3}{16}-\frac{2}{3}\frac{K_{\rm turb}}{v_{\rm esc}^2},
        \label{ante_turb}
        \end{equation}
        where $K_{\rm turb}$ is the specific turbulent kinetic energy, and where this expression is appropriate to anisotropic turbulence with Reynolds stress tensor components of $R_{rr}=R_{\theta\theta}+R_{\phi\phi}$.\footnote{For clarity, equation (\ref{ante_turb}) is quoted here in the limit $2K_{\rm turb}\ll c_T^2$; for the full analysis, see \cite{Raives2021}.} 
                
        These 
        semi-analytic works 
        assumed that the post-shock thermal content of the matter can be set by hand. This was done as an expedient to simplify the thermodynamics of the post-shock flow and to make the underlying physics as clear as possible.  However, in general, the immediate post-shock sound speed is set by the shock jump conditions and the equation of state, the potential microphysics of nuclear dissociation and other processes, and it is not a free parameter. The material falling into the shock from infinity experiences a well-defined amount of shock heating. 
        
        In this paper, we explore the consequences of combining the antesonic condition with the inevitable shock heating that must accompany this physical system. In Section \ref{section:shock_heating}, we first compare the post-shock sound speed from shock heating alone with the antesonic condition in equation (\ref{eq:antepoly}). We consider adiabatic indices, $\gamma$, that characterize the relationship between the post-shock pressure, $P$, and internal energy density, $e$, via $P = \left(\gamma-1\right) e$, but note that the adiabatic and polytropic indices (where the latter relates the pressure and density via $P \propto \rho^{\gamma}$) should be approximately equal in these scenarios where convection is both efficient and the dominant mode of energy transport. For $\gamma=4/3$, as is appropriate for  supernovae (e.g., \citealt{Janka2001}), shock heating alone increases the sound speed to a substantial fraction of the antesonic limit, which we argue may be the reason that supernova simulations are often ``close" to explosion, in the sense that relatively small changes to the physics can lead to explosions. 
        
        We also show that the post-shock sound speed from shock heating alone is equal to or greater than the maximum value allowed by the antesonic condition for $\gamma\ge5/3$. Similarly, in Section \ref{sec:shock_diverges} we show that the steady-state shock radius diverges as $\gamma\rightarrow5/3$. These arguments suggest a fundamental limit on shock-bounded accretion flows: for $\gamma<5/3$, stable accretion is possible, while for $\gamma\ge5/3$ we expect that time-steady shock solutions are unstable to time-dependent perturbations and that it is thus impossible to maintain a stable shock solution when $\gamma\ge5/3$. Using a global stability analysis and hydrodynamical tests, in Section \ref{sec:stability} we verify this hypothesis. In Section \ref{section:conclusion} we summarize and conclude.
                
    \section{The Post-Shock Sound Speed}
    \label{section:shock_heating}
        We consider a standing shockwave located at unspecified radial distance from a central object with mass $M$, specialized to the case where the upstream (pre-shock) medium is in pressure-less free-fall. The Rankine-Hugoniot shock-jump conditions are then
        \begin{align}
            \rho_1 v_1 &= \rho_2 v_{\rm esc} \nonumber\\
            P_1+\rho_1 v_1^2 &= \rho_2 v_{\rm esc}^2 \nonumber \\
            \epsilon_1+\frac{P_1}{\rho_1}+\frac{v_1^2}{2} &= \frac{v_{\rm esc}^2}{2},
            \label{eq:jump}
        \end{align}
        where $v_{\rm esc}$ is the escape velocity at the shock radius, $\rho$ is the mass density, $P$ is the thermal pressure, and $\epsilon$ is the specific internal energy. The left hand side denotes quantities just downstream of the shock and the right hand side denotes values just upstream. The downstream medium produces a subsonic accretion flow governed by the standard equations of spherically symmetric hydrodynamics:
        \begin{align}
            \frac{\partial \rho}{\partial t}+\frac{1}{r^2}\frac{\partial}{\partial r}\left[r^2\rho v\right] &= 0, \label{cont1}\\
            \frac{\partial v}{\partial t}+v\frac{\partial v}{\partial r}+\frac{1}{\rho}\frac{\partial P}{\partial r} &= -\frac{GM}{r^2}, \label{rmom1}\\
            \frac{\partial s}{\partial t}+v\frac{\partial s}{\partial r} &= 0, \label{gasen1}
        \end{align}
        where $s = \ln\left(P/\rho^{\gamma}\right)$ is the specific entropy of the fluid and $\gamma$ is the adiabatic index. Time-steady accretion proceeds with $\partial/\partial t = 0$ in these relations.
        
        Previous analyses of the antesonic condition ignored the energy equation, allowing the energy balance at the shock to freely vary in order to find the maximum energy content (assuming some arbitrary heating mechanism in the post-shock medium) for which shocked accretion could be sustained \citep{Pejcha2012,Raives2018,Raives2021}.  For the case of pressure-less free-fall above the shock, this limit is given in equation~\eqref{eq:antepoly}.

        Including the energy equation and solving equations (\ref{eq:jump}), we derive the well-known result that the infalling fluid is shock-heated to a sound speed of 
        \begin{equation}
            \xi_{\rm sh} = \frac{c_s^2}{v_{\rm esc}^2}=\frac{2\gamma(\gamma-1)}{(\gamma+1)^2}
            \label{eq:postshock}
        \end{equation}
        immediately downstream of the shock. This means that the post-shock region does not need to be heated from $\xi=0$ (zero thermal content) to $\xi=\xi_{\rm ante}$ (the critical condition for explosion; Equation~\ref{eq:antepoly}), but only from $\xi=\xi_{\rm sh}$ to $\xi=\xi_{\rm ante}$. The difference between the antesonic value and the shock heating value can be written as
        \begin{equation}
            \Delta\xi = \xi_{\rm ante} - \xi_{\rm sh} = \left(\frac{3\gamma}{16}\right)\frac{(\gamma-7)(\gamma-5/3)}{(\gamma+1)^2}.
            \label{eq:defecit}
        \end{equation}
        This writing of the expression shows that for a non-relativistic monatomic ideal gas with $\gamma=5/3$, $\Delta\xi(\gamma=5/3)=0$, and that for $\gamma>5/3$, the post-shock sound speed from shock heating exceeds the maximum value allowed by the antesonic condition and $\Delta\xi(\gamma>5/3)$ is negative.\footnote{Equation (\ref{eq:defecit}) also shows that $\Delta\xi\ge0$ for $\gamma\ge7$. However, we are not aware of contexts where such large values of $\gamma$ are physical.}
        
        The direct implication of this result is that for $\gamma>5/3$, it is impossible to simultaneously satisfy the time-steady Euler equation self-consistently with the shock jump conditions: shock-heating alone provides an increase in the sound speed that is greater than the maximum allowed for a stable configuration. We thus expect that it is impossible to maintain steady accretion for $\gamma>5/3$. The case $\gamma=5/3$ is neutral ($\Delta\xi=0$), with the immediate post-shock sound speed precisely equal to the critical antesonic value. We hypothesize that an equilibrium time-steady configuration with $\gamma=5/3$ would be unstable to time-dependent perturbations. In accord with this expectation, in Section \ref{sec:shock_diverges}, we show that the shock radius diverges as $\gamma\rightarrow 5/3$ and in Section \ref{sec:stability} we show that these configurations are indeed globally unstable to time-dependent perturbations.

        \begin{figure}
            \centering \includegraphics[width=\linewidth]{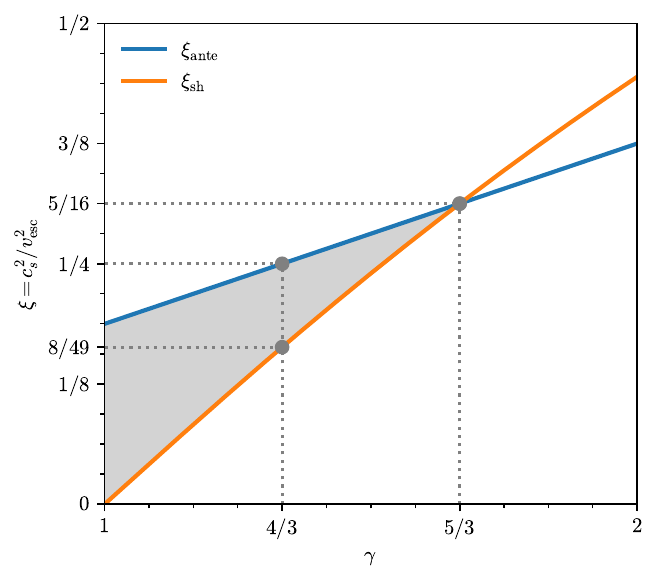}
            \caption{The critical antesonic ratio ($\xi_{\rm ante}$; eq.~\ref{eq:antepoly}, blue) and the antesonic ratio from shock heating alone ($\xi_{\rm sh}$; eq.~\ref{eq:postshock}, orange), as a function of $\gamma$.  $\xi_{\rm ante}$ is an upper limit on the allowed $\xi$ at the shock, and $\xi_{\rm sh}$ is a lower limit; thus, the grey shaded region represents the allowed range of $(\xi,\gamma)$ at the shock.  The antesonic deficit  is the difference between $\xi_{\rm ante}$ and $\xi_{\rm sh}$ (eq.~\ref{eq:defecit}). We highlight the  value of $\xi$ at the crossing point when $\gamma=5/3$: $\xi_{\rm ante}=\xi_{\rm sh}=5/16$. We also highlight  $\gamma=4/3$,  which is a typical value for the medium in core-collapse supernovae.}
            \label{fig:gamma}
        \end{figure}

        Focusing on the supernova problem, we note that the post-shock medium is dominated by a near-relativistic fluid with $\gamma\simeq 4/3$ (e.g., \citealt{Janka2001}). In that case, equation (\ref{eq:defecit}) becomes
        $\Delta\xi(\gamma=4/3)=(17/196)\simeq0.0867$. For $\gamma=4/3$, the increase in the sound speed across the shock is {\it not} above the critical antesonic limit and thus stable accretion according to this criterion can 
        be maintained. This is consistent with the numerical experiments in \cite{Raives2018} and \cite{Pejcha2012}. To see the fractional increase in $\xi$ required to reach the antesonic limit of equation (\ref{eq:antepoly}) after shock heating, we can take the ratio:
        \begin{equation}
            \frac{\xi_{\rm sh}}{\xi_{\rm ante}}=\frac{32}{3}\frac{(\gamma-1)}{(\gamma+1)^2}=\frac{32}{49}\,\,\,(\gamma=4/3).
            \label{ante_ratio}
        \end{equation}
        That is, shock heating alone brings $c_s^2$ (or $c_s$) to within $32/49\simeq0.653$ (or $2^{5/2}/7\simeq0.808$) of the antesonic limit. This suggests the underlying reason why supernova simulations that would otherwise fail to explode require only relatively modest changes to the heating rate to change the outcome (e.g., \citealt{Thompson2005}): shock heating is not enough to instigate explosion, but it is close; the post-shock sound speed is $\sim81$\% of the requirement for explosion. While it is intuitive that shock heating produces a gas with specific internal thermal energy of order $v_{\rm esc}^2$, and while it is equally intuitive that the explosion might be initiated when the same condition is met, this simple model problem provides a precise quantitative explanation in equation (\ref{ante_ratio}) for why supernova simulations are ``close" to explosion for a wide range of parameters (see discussion in  \S\ref{section:conclusion}). 

        Figure \ref{fig:gamma} summarizes these comparisons by showing $\xi_{\rm ante}$ and $\xi_{\rm sh}$ as a function of $\gamma$. For $\gamma<5/3$, $\xi_{\rm ante}>\xi_{\rm sh}$ and stable time-steady accretion is possible (gray region). For $\gamma=4/3$ there is a well-defined ratio or difference between $\xi_{\rm ante}$ and $\xi_{\rm sh}$ given by equations (\ref{eq:defecit}) and (\ref{ante_ratio}) above. For $\gamma$ greater than the critical value of $5/3$, shock heating is larger than the maximum for stable time-steady accretion.

        It is worth noting that the post-shock turbulence driven by convection and other instabilities in the supernova problem is characterized by $\gamma\simeq2$ in high-resolution three-dimensional simulations \citep{Radice2016}. Additionally, other works show that pre-shock turbulence can decrease the critical neutrino luminosity for explosion \citep{Couch2013a}. $\gamma=2$ is above the $\gamma=5/3$ limit established in equation (\ref{eq:defecit}) and Figure \ref{fig:gamma}. The fact that the post-shock medium in supernovae is characterized by both a thermal pressure from a near-relativistic gas with $\gamma\simeq4/3$ and turbulence with approximately $\gamma\simeq2$ motivates a future exploration of the antesonic condition with a post-shock model for turbulence, combined with shock heating. As in equation (\ref{ante_turb}) from \cite{Raives2021}, we expect the combination of shock heating and turbulent pressure at the shock \citep{Murphy2013} to reduce the antesonic ``deficit," making the required heating rate for explosion lower, as implied by simulations (e.g., \citealt{Murphy2008,Couch2015a}.) 

        \begin{figure}
            \centering \includegraphics[width=\linewidth]{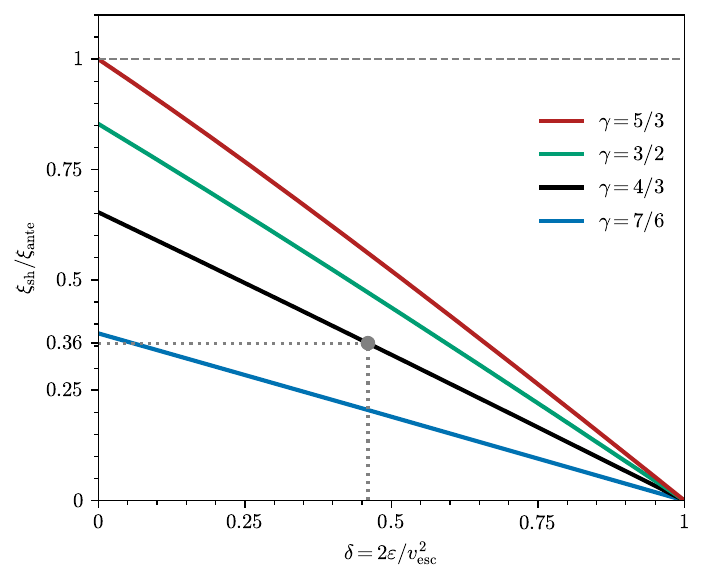}
            \caption{Equation (\ref{eq:xish_xiante_S}) as a function of the dissociation parameter $\delta$ (eq.~\ref{eq:S}). $\xi_{\rm sh}/\xi_{\rm ante}$ is the ratio of the heating supplied by shock heating alone to the critical value. For $\delta=0$ and $\gamma=5/3$, $\xi_{\rm sh}/\xi_{\rm ante}=1$, indicating that shock heating alone is enough to destabilize the shock. For $\gamma=4/3$ and $\delta=0$, $\xi_{\rm sh}/\xi_{\rm ante}=32/49\simeq0.65$. For larger values of $\delta$ the ratio decreases. We highlight the value given in equation (\ref{eq:delta}) for concreteness.}
            \label{fig:xish_xiante_delta}
        \end{figure}

        \subsection{Nuclear Dissociation}
        \label{section:dissociation}
        
        There is an important stabilizing factor in the supernova problem: nuclear dissociation as the massive stellar core falls through the accretion shock around the proto-neutron star. If we repeat the shock heating analysis that leads to equation (\ref{eq:postshock}), but add a term $\varepsilon$ [ergs/g] for nuclear dissociation to the left hand side of the energy equation, we find that \citep{Thompson2000,Fernandez2009a,Fernandez2009b}
        \begin{equation}
            \xi_{\rm sh}=\frac{\gamma}{(\gamma+1)^2}(\gamma-S)(1+S),
            \label{eq:xish_S}
        \end{equation}
        where
        \begin{equation}
            S=\left[1+\left(\gamma^2-1\right)\delta\right]^{1/2},
            \label{eq:S}
        \end{equation}
        and $\delta = \varepsilon/(v_{\rm esc}^2/2)$. For $\delta=0$ (no dissociation losses), $S=1$ and $\xi_{\rm sh}$ reduces to equation (\ref{eq:postshock}). However, for $\delta=1$, $S=\gamma$ and equation (\ref{eq:xish_S}) shows that $\xi_{\rm sh}=0$: all of the kinetic energy of the free-falling material goes into dissociation and there is no post-shock thermal energy. A useful rewriting of equation (\ref{ante_ratio}) that makes the dependence on $\delta$ explicit is 
        \begin{equation}
            \frac{\xi_{\rm sh}}{\xi_{\rm ante}}=\frac{16}{3}\frac{(\gamma-1)}{(\gamma+1)}\left(\frac{1+S}{\gamma+S}\right)\left(1-\delta\right),
            \label{eq:xish_xiante_S}
        \end{equation}
        which reduces to equation (\ref{ante_ratio}) when $\delta = 0$ and $S=1$. Figure \ref{fig:xish_xiante_delta} shows that $\xi_{\rm sh}/\xi_{\rm ante}$ decreases as $\delta$ increases, as expected. For larger $\delta$, more of the gravitational binding energy of the infalling material is used for dissociation, there is  correspondingly less postshock thermal energy, and the flow is further from instability and explosion. 
        
        For complete dissociation from iron to free neutrons and protons, $\varepsilon\simeq 8.8 \,{\rm MeV/baryon}$. The numerical value of $\varepsilon$ decreases for partial dissociation, or as successively lower mass nuclei are accreted from the progenitor. Scaling,
        \begin{equation}
            \delta=\frac{2\varepsilon}{v_{\rm esc}^2}\simeq 0.46\,\varepsilon_{8.8}R_{100}M_{1.4}^{-1},
            \label{eq:delta}
        \end{equation}
        where $R_{100}=R/100$\,km is the shock radius, $M_{1.4}=M/1.4$\,M$_\odot$, and $\varepsilon_{8.8}\simeq\varepsilon/(8.8 \,{\rm MeV/baryon})$. Note that we expect physical values of $\delta$ to be self-limiting in the sense that larger shock radii will produce lower post-shock temperatures and incomplete dissociation (i.e. leaving $\alpha$ particles), lowering $\varepsilon$. The black line in Figure \ref{fig:xish_xiante_delta} shows $\xi_{\rm sh}/\xi_{\rm ante}$ for $\gamma=4/3$. Using $\delta=0.46$, $S=(1+(7/9)\delta)^{1/2}\simeq 1.165$, so that $(\gamma-S)\simeq0.168$, which  yields $\xi_{\rm sh}\simeq0.089$. Thus, a typical value for $\xi_{\rm sh}/\xi_{\rm ante}$ including dissociation is $0.36$, or that the post-shock sound speed relative to the critical value is $(\xi_{\rm sh}/\xi_{\rm ante})^{1/2}\simeq0.60$. Thus, nuclear dissociation has a stabilizing effect on the accretion flow. Including dissociation, this calculation shows that the immediate post-shock medium has a thermal content that is about 60\% of that required for explosion. The importance of nuclear dissociation in numerical models of supernova and shock dynamics was explored by \cite{Fernandez2009a,Fernandez2009b}.

    \subsection{The Shock Radius}
    \label{sec:shock_diverges}
        
        We can determine the shock radius when the post-shock medium is heated by shock heating alone, and when it is at the antesonic limit. In both cases, we show that the shock radius diverges as $\gamma\rightarrow5/3$. 
        
        \subsubsection{The Shock Radius with Shock Heating Alone} For the case of shock heating alone, we can write equation (\ref{eq:postshock}) as
        \begin{equation}
            \frac{c_{s}^2}{v_{\rm esc}^2} = \gamma\frac{P_{\rm in}}{\rho_{\rm in}^\gamma} \rho_1^{\gamma-1}\frac{R_{\rm sh}}{2GM} = \xi_{\rm sh},
        \end{equation}
        where $\rho_1$ is the post-shock density, and $P_{\rm in}$ and $\rho_{\rm in}$ are the pressure and density at an inner reference radius $r_{\rm in}$ interior to the shock (e.g., the radius of the central object or the radius where the flow ceases to be adiabatic). $R_{\rm sh}$ is the radius of the shock when only shock heating sets the post-shock thermal content of the medium. From the time-steady and pressure-less free-fall assumptions $\rho_1$ can be written in terms of $R_{\rm sh}$ and $\dot{M}$:
        \begin{equation}
            \rho_1 = \frac{\gamma+1}{\gamma-1}\rho_2 = \frac{\gamma+1}{\gamma-1}\frac{|\dot{M}|}{4\pi R_{\rm sh}^{3/2} \sqrt{2GM}}.
        \end{equation}
        With this, we can solve directly for the $R_{\rm sh}$ with only shock heating in terms of $P_{\rm in}$ and $\rho_{\rm in}$:
        \begin{equation}
            R_{\rm sh} = \left[
            4\frac{GM\rho_{\rm in}^\gamma}{P_{\rm in}}\frac{\gamma-1}{(\gamma+1)^2}
            \left(\frac{\gamma+1}{\gamma-1}\frac{|\dot{M}|}{4\pi\sqrt{2GM}}\right)^{1-\gamma}
            \right]^{2/(5-3\gamma)}.
            \label{eq:rsh_sh}
        \end{equation}
        Importantly, this expression diverges as $\gamma\rightarrow5/3$, which again suggests that time-steady accretion flows bounded by a standoff shockwave are impossible when $\gamma\ge5/3$.
        
        We can go further by noting that in the shock-heating only case, the infalling material has Bernoulli parameter $B=v^2/2+\epsilon+(P/\rho)-GM/r=0$ in both the pre- and post-shock medium. Using equation~(\ref{eq:postshock}) and $B=0$ we can connect the conditions in the immediate post-shock medium to those at the reference radius $r_{\rm in}$.  This allows one to eliminate the dependence on $P_{\rm in}$ in equation (\ref{eq:rsh_sh}) in favor of $\rho_{\rm in}$ and $r_{\rm in}$, which might be set by a condition on radiative equilibrium or optical depth in a specific astrophysical application (e.g., the neutrinosphere or the gain radius in the supernova problem). For any $\gamma$,  equation (\ref{eq:rsh_sh}) can be written as 
         \begin{equation}
             \frac{R_{\rm sh}}{r_{\rm in}}=\left[\frac{4\gamma}{(\gamma+1)^2}\left(\frac{\gamma-1}{\gamma+1}\right)^{\gamma-1}\frac{D^{\gamma-1}}{1-D^{-2}}\right]^{2/(5-3\gamma)},
             \label{eq:rsh_gamma}
         \end{equation}
         where 
         \begin{equation}
             D=\frac{\rho_{\rm in}}{\rho_{\rm ff}(r_{\rm in})}=\frac{v_{\rm ff}(r_{\rm in})}{|v_{\rm in}|}=\frac{4\pi r_{\rm in}^{3/2}\sqrt{2GM}\,\rho_{\rm in}}{|\dot M|}
             \label{eq:bigD}
         \end{equation} 
         is the density at $r_{\rm in}$ in units of the free-fall density (or, by continuity, the inverse ratio of the velocities).  Note that $R_{\rm sh}/r_{\rm in}\rightarrow\infty$ as $\gamma\rightarrow5/3$ for any $D>4$, and that $R_{\rm sh}/r_{\rm in}>1$ only if $D>(\gamma+1)/(\gamma-1)$ for subsonic flows at $r_{\rm in}$. As an example, taking $\gamma=4/3$ in equation (\ref{eq:rsh_gamma}), 
          \begin{equation}
          \frac{R_{\rm sh}}{r_{\rm in}}=\left(\frac{48}{49}\right)^2\frac{(D/7)^{2/3}}{(1-D^{-2})^2}.    
          \label{eq:rsh_sh_bigD_gamma43}
          \end{equation}
          $D>7$ is required for $R_{\rm sh}>r_{\rm in}$, as required by the strong shock jump condition for $\gamma = 4/3$. 
          
        \subsubsection{The Shock Radius at the Antesonic Limit} We can also consider the case where the antesonic ratio at the shock is the critical value $\xi(R_{\rm ante}) = \xi_{\rm ante}=3\gamma/16$. In this case, the relationship between the upstream and downstream densities differs from the case of shock heating alone and we find that
        \begin{equation}
            \rho_1 = \frac{\gamma + \sqrt{\gamma(\gamma-4\xi_{\rm ante})}}{2\xi_{\rm ante}}\rho_2= 4\rho_2,
            \label{eq:rho1_rho2_ante}
        \end{equation}
        independent of $\gamma$. Thus, the shock radius at the antesonic limit is given by
        \begin{equation}
            R_{\rm ante} = \left[
            \frac{3}{8}\frac{GM \rho_{\rm in}^\gamma}{P_{\rm in}}\left(\frac{|\dot{M}|}{\pi\sqrt{2GM}}\right)^{1-\gamma}
            \right]^{2/(5-3\gamma)}.
            \label{eq:rsh_ante}
        \end{equation}
         This expression also diverges as $\gamma\rightarrow 5/3$.

          We can eliminate $P_{\rm in}$ in equation (\ref{eq:rsh_ante}) by again considering the Bernoulli parameter. At the antesonic limit, the post-shock medium has 
          \begin{equation}
          B=\frac{GM}{R_{\rm ante}}\frac{3}{16}\frac{(5-3\gamma)}{(\gamma-1)}.
          \label{eq:ante_bernoulli}
          \end{equation}
         Using $B$ to connect the post-shock medium with the inner reference radius $r_{\rm in}$, we find the expression
          \begin{equation}
              \frac{3\gamma}{8(\gamma-1)}\left(\frac{D}{4}\right)^{\gamma-1}\hspace{-0.2cm}x^{-(5-3\gamma)/2}-\frac{3}{16}\frac{(5-3\gamma)}{(\gamma-1)}\frac{1}{x}=1-\frac{1}{D^2},
              \label{eq:rsh_ante_bigD}
          \end{equation}
          where $x=R_{\rm ante}/r_{\rm in}$. For general values of $\gamma$, this equation can be solved numerically. As expected from equation (\ref{eq:rsh_ante}), $R_{\rm ante}/r_{\rm in}\rightarrow\infty$ as $\gamma\rightarrow5/3$. For $\gamma < 5/3$, $R_{\rm ante}>R_{\rm sh}$. $R_{\rm ante}/R_{\rm sh}\rightarrow e$ as $\gamma\rightarrow5/3$ for $D>4$. For $\gamma=4/3$ (and for several other values of $\gamma$), equation (\ref{eq:rsh_ante_bigD}) can be solved analytically:
          \begin{equation}
              \frac{R_{\rm ante}}{r_{\rm in}}=\frac{9}{16}\displaystyle\frac{\left[\left( D/4\right)^{1/3}+\sqrt{\left(D/4\right)^{2/3}-1+D^{-2}} \right]^2}{\left(1-D^{-2}\right)^2}.
              \label{eq:rsh_ante_bigD_gamma43}
          \end{equation}
          $D$ must be $>4$ for $R_{\rm ante}>r_{\rm in}$, a requirement on the solution that originates from equation~(\ref{eq:rho1_rho2_ante}). For $\gamma=4/3$, $R_{\rm ante}/R_{\rm sh}=7^{14/3}/2^{34/3}\simeq3.405$ for $D\gg1$.
          
    \section{Global (In-)Stability of Adiabatic Shocks}
    \label{sec:stability}
        
    The preceding analysis strongly suggests that $\gamma = 5/3$ divides hydrodynamically stable ($\gamma < 5/3$) and unstable ($\gamma > 5/3$) standing shocks when the fluid is adiabatic. In Section \ref{sec:analytic} we demonstrate this aspect of the solutions directly through a global stability analysis of the spherically symmetric Euler equations, and show that they are unstable to radial perturbations when $\gamma \ge 5/3$. This is distinct from the standing accretion shock instability \citep{Foglizzo2002,Foglizzo2007,Blondin2003}, because our analysis is for \emph{radial} perturbations. In Section \ref{sec:numerical}, we present the results of one-dimensional hydrodynamical simulations that validate both the stability of solutions with $\gamma < 5/3$ and the eigenvalues derived in Section \ref{sec:analytic}, and the instability of the solutions with $\gamma = 5/3$. This allows us to test the unperturbed shock solutions derived in equations (\ref{eq:rsh_sh}) and (\ref{eq:rsh_gamma}).

    Throughout this section we denote the shock radius by $R$ and the unperturbed shock radius by $R_0$. Thus, $R_0=R_{\rm sh}$ from Section \ref{sec:shock_diverges} and equations (\ref{eq:rsh_sh}) and (\ref{eq:rsh_gamma}). 

    \subsection{Perturbation analysis}
    \label{sec:analytic}
        
        Here, we modify the usual shock-jump conditions by not assuming the shock velocity to be zero; with this assumption relaxed, they become: 
        \begin{align}
            v(R) &= \frac{2}{\gamma+1}V+\frac{\gamma-1}{\gamma+1}v_{2},\\
            \rho(R) &= \frac{\gamma+1}{\gamma-1}\rho_{2},\\
            P(R) &= \frac{2}{\gamma+1}\left(V-v_{2}\right)^2\rho_{2},
        \end{align}
        where $R$ is the shock radius and $V = \partial R/\partial t$ is the shock velocity. We have assumed that the shock is strong and we have therefore neglected contributions from the finite upstream gas pressure.
        
        We now assume that the ambient gas is in pressureless freefall and time steady, which is a good approximation over timescales comparable to the freefall time from the shock. Then we have    
        \begin{equation}
            v_{2}(R) = -\sqrt{\frac{2GM}{R}}, \,\,\, \rho_{2}(R) = R^{-3/2}.
        \end{equation}
      We also change variables from $r$ and $t$ to $\varrho$ and $\tau$, where  
        \begin{equation}
           \varrho = \frac{r}{R}, \,\,\, \frac{\partial \tau}{\partial t} = \frac{\sqrt{2GM}}{R^{3/2}},
        \end{equation}
        and we introduce the dimensionless velocity, density, and pressure as
        \begin{equation}
        \begin{split}
            v &= \sqrt{\frac{2GM}{R}}f(\varrho,\tau),\\
            \rho &= R^{-3/2}g(\varrho,\tau),\\
            P &= \frac{2GM}{R}R^{-3/2}h(\varrho,\tau).
        \end{split}
        \end{equation}
        Then the fluid equations and boundary conditions become   
        \begin{equation}
            \frac{\partial g}{\partial \tau}-\frac{V}{\sqrt{\frac{2GM}{R}}}\left(\frac{3}{2}g+\varrho\frac{\partial g}{\partial \varrho}\right)+\frac{1}{\varrho^2}\frac{\partial}{\partial \varrho}\left[\varrho^2g f\right] = 0, \label{contdim}
        \end{equation}
        \begin{equation}
            \frac{\partial f}{\partial \tau}-\frac{V}{\sqrt{\frac{2GM}{R}}}\left(\frac{1}{2}f+\varrho\frac{\partial f}{\partial \varrho}\right)+f\frac{\partial f}{\partial \varrho}+\frac{1}{g}\frac{\partial h}{\partial \varrho} = -\frac{1}{2\varrho^2}, \label{rmomdim}
        \end{equation}
        \begin{align}
            \frac{\partial}{\partial \tau}\ln\left(\frac{h}{g^{\gamma}}\right) &- \frac{V}{\sqrt{\frac{2GM}{R}}}\left(\frac{1}{2}\left(5-3\gamma\right)+\varrho\frac{\partial}{\partial \varrho}\ln\left(\frac{h}{g^{\gamma}}\right)\right)\nonumber
            \\ &+ f\frac{\partial}{\partial \varrho}\ln\left(\frac{h}{g^{\gamma}}\right) = 0, \label{gasendim}
        \end{align}
        \begin{equation}
        \begin{split}
            f(1) &= \frac{2}{\gamma+1}\frac{V}{\sqrt{\frac{2GM}{R}}}-\frac{\gamma-1}{\gamma+1}, \\
            h(1) &= \frac{2}{\gamma+1}\left(\frac{V}{\sqrt{\frac{2GM}{R}}}+1\right)^2, \\
            g(1) &= \frac{\gamma+1}{\gamma-1}. \label{bcdim}
        \end{split}
        \end{equation}
        
        Equations \eqref{contdim} -- \eqref{bcdim} make no assumptions about the shock velocity, but we now look for ``unperturbed'' solutions that have $V \equiv 0$ and $f$, $g$, and $h$ independent of $\tau$, which we denote with a subscript-0. Then the unperturbed functions satisfy
         \begin{equation}
            \frac{1}{\varrho^2}\frac{d}{d\varrho}\left[\varrho^2f_0g_0\right] = 0, \label{ss1}
        \end{equation}
        \begin{equation}
            f_0\frac{df_0}{d\varrho}+\frac{1}{g_0}\frac{dh_0}{d\varrho} = -\frac{1}{2\varrho^2}, \label{ss2}
        \end{equation}
        \begin{equation}
            f_0\frac{d}{d\varrho}\ln\left(\frac{h_0}{g_0^{\gamma}}\right) = 0, \label{ss3}
        \end{equation}
        \begin{equation}
            f_0(1) = -\frac{\gamma-1}{\gamma+1},\,\,\,h_0(1) = \frac{2}{\gamma+1},\,\,\,g_0(1) = \frac{\gamma+1}{\gamma-1}.
        \end{equation}
        These equations can be combined into a single, algebraic expression to be solved for $f_0(\varrho)$:
        \begin{equation}
        \varrho^{\,2\gamma-3}\left(1-f_0^2\varrho\right)=\frac{4\gamma}{(\gamma+1)^2}\left[\frac{(\gamma+1)\,|f_0|}{\gamma-1}\right]^{1-\gamma}.
        \label{eq:f0_varrho}
        \end{equation}
        Writing $D=1/(|f_0|\varrho^{1/2})$ (see eq.~\ref{eq:bigD}), which is the local density in units of the local free-fall density, equation \eqref{eq:f0_varrho} becomes equation (\ref{eq:rsh_gamma}) with the substitution $r_{\rm in} \rightarrow \varrho R_{\rm sh}$. Thus, equation (\ref{eq:rsh_gamma}) holds at any radius interior to the shock and is the solution for the time-steady unperturbed shock radius $R_{\rm sh}$ (or $R_0$) in terms of $D$ and $\gamma$. Equations (\ref{ss1}) - (\ref{ss3}) were also derived in \citet{Lidov1957, Chevalier1989, Houck1992, Blondin2003}; see also the relativistic generalizations in the Schwarzschild metric in \citet{Kundu2022}. 
        
        Depending on the value of $\gamma$, the unperturbed solutions display qualitatively different behavior: the solutions ``settle'' and approach zero velocity near the origin when $\gamma < 3/2$, they accelerate (in terms of the absolute value of the fluid velocity) as $\varrho \rightarrow 0$ when $\gamma > 3/2$, and when $\gamma = 3/2$ the solutions approach a constant velocity as $\varrho \rightarrow 0$ (see eq.~\ref{eq:f0_varrho}). Equation (\ref{eq:f0_varrho}) highlights the case of $\gamma=3/2$. For $\gamma = 5/3$ there is an exact and analytic solution, as also noted by \citet{Blondin2003}, which is 
        \begin{equation}
            f_0(\varrho) = -\frac{1}{4}\varrho^{-1/2},\,\,\,g_0(\varrho) = 4\varrho^{-3/2},\,\,\,h_0 = \frac{3}{4}\varrho^{-5/2}.
        \end{equation}
        For $\gamma > 5/3$, the solutions are accelerated to super-freefall speeds by the pressure gradient and terminate in a sonic point at a finite distance interior to the shock (see, for reference, the left panel of Figure 4 in \citealt{Kundu2022}).
        
        We now let there be perturbations to the velocity, density, pressure, and shock position; we denote the perturbed fluid variables by subscript-1 quantities, i.e., we let $f = f_0(\varrho)+f_1(\varrho,\tau)$, $R = R_0\left\{1+R_1(\tau)\right\}$, etc. Then the first-order fluid equations, obtained by keeping only leading-order terms in subscript-1 quantities after expanding Equations \eqref{contdim} -- \eqref{bcdim}, are
           \begin{eqnarray}
            \frac{\partial g_1}{\partial \tau}&-&\frac{\partial R_1}{\partial \tau}\left(\frac{3}{2}g_0+\varrho\frac{\partial g_0}{\partial \varrho}\right) \nonumber \\
            &+&\frac{1}{\varrho^2}\frac{\partial}{\partial \varrho}\left[\varrho^2\left(g_0f_1+f_0g_1\right)\right] = 0,
        \end{eqnarray}
        \begin{eqnarray}
            \frac{\partial f_1}{\partial \tau}&-&\frac{\partial R_1}{\partial \tau}\left(\frac{1}{2}f_0+\varrho\frac{\partial f_0}{\partial \varrho}\right)\nonumber \\
            &+&\frac{\partial}{\partial \varrho}\left[f_0f_1\right]+\frac{1}{g_0}\frac{\partial h_1}{\partial \varrho}-\frac{g_1}{g_0^2}\frac{\partial h_0}{\partial \varrho} = 0,
        \end{eqnarray}
        \begin{eqnarray}
            \frac{\partial}{\partial \tau}\left[\frac{h_1}{h_0}-\frac{\gamma g_1}{g_0}\right]&-&\frac{1}{2}\frac{\partial R_1}{\partial \tau}\left(5-3\gamma\right) \nonumber \\
            &+&f_0\frac{\partial}{\partial \varrho}\left[\frac{h_1}{h_0}-\frac{\gamma g_1}{g_0}\right] = 0,
        \end{eqnarray}
        \begin{equation}
            f_1(1) = \frac{2}{\gamma+1}\frac{\partial R_1}{\partial \tau},\,\,\,h_1(1) = \frac{4}{\gamma+1}\frac{\partial R_1}{\partial \tau},\,\,\,g_1(1) = 0.
        \end{equation}
        We now take the Laplace transform of these equations, where
         \begin{equation}
            \tilde{f}_1(\varrho,\sigma) = \int_0^{\infty}f_1(\varrho,\tau)e^{-\sigma\tau}d\tau
        \end{equation}
        is the Laplace transform of $f_1$ and similarly for the other variables. The eigenmodes are then the poles of the Laplace-transformed variables; dividing the Laplace-transformed equations by $\tilde{R}_1$ then gives the three eigenmode equations and boundary conditions:
        \begin{eqnarray}
            \sigma\tilde{g}_1&-&\sigma\left(\frac{3}{2}g_0+\varrho\frac{\partial g_0}{\partial \varrho}\right) \nonumber \\
            &+&\frac{1}{\varrho^2}\frac{\partial}{\partial \varrho}\left[\varrho^2\left(g_0\tilde{f}_1+f_0\tilde{g}_1\right)\right] = 0, \label{contl}
        \end{eqnarray}
        \begin{eqnarray}
            \sigma\tilde{f}_1-\sigma\left(\frac{1}{2}f_0+\varrho\frac{\partial f_0}{\partial \varrho}\right)&+&\frac{\partial}{\partial \varrho}\left[f_0\tilde{f}_1\right] \nonumber \\
            &+&\frac{1}{g_0}\frac{\partial \tilde{h}_1}{\partial \varrho}-\frac{\tilde{g}_1}{g_0^2}\frac{\partial h_0}{\partial \varrho} = 0,
        \end{eqnarray}
        \begin{eqnarray}
            \sigma\left(\frac{\tilde{h}_1}{h_0}-\frac{\gamma \tilde{g}_1}{g_0}\right)&-&\frac{1}{2}\sigma\left(5-3\gamma\right) \nonumber \\
            &+&f_0\frac{\partial}{\partial \varrho}\left[\frac{\tilde{h}_1}{h_0}-\frac{\gamma \tilde{g}_1}{g_0}\right]=0, \label{gasenl}
        \end{eqnarray}
        \begin{equation}
            \tilde{f}_1(1) = \frac{2\sigma}{\gamma+1},\,\,\, \tilde{h}_1(1) = \frac{4\sigma}{\gamma+1},\,\,\,\tilde{g}_1(1) = 0. \label{bcl}
        \end{equation}
        
        To solve Equations \eqref{contl} -- \eqref{gasenl} subject to the boundary conditions at the shock (eq.~\ref{bcl}), we need a fourth boundary condition that takes place in the interior of the flow. For this boundary condition, we let the inner surface occur at a fixed radius $r_{\rm in}$, and the velocity (to first order) at this radius is
          \begin{multline}
            v(r_{\rm in}) = \sqrt{\frac{2GM}{R_0}} \\ 
            \times\left\{f_0(\varrho_{\rm in})-R_1\left(\frac{1}{2}f_0(\varrho_{\rm in})+\varrho_{\rm in}f_0'(\varrho_{\rm in})\right)+f_1(\varrho_{\rm in})\right\},
        \end{multline}
        where $\varrho_{\rm in} \equiv r_{\rm in}/R_0$. If the velocity at this inner radius is not equal to the unperturbed velocity, then the system will be secularly driven out of equilibrium. Or, put another way that is perhaps more physically motivated, the velocity at the inner radius is maintained at a constant value that is set by the physics of the problem, and the shock adjusts its location to enable the self-similar solution to match the imposed velocity at this radius; see the discussion in Section \ref{sec:numerical} and the results of the hydrodynamical simulations. 
        
        Thus, for systems that are able to retain at least an approximate time-steady equilibrium, the boundary condition at the inner surface that is satisfied by the eigenmodes is
          \begin{equation}
            \tilde{f}_1(\varrho_{\rm in}) = \frac{1}{2}f_0(\varrho_{\rm in})+\varrho_{\rm in}f_0'(\varrho_{\rm in}). \label{f1bc}
        \end{equation}
        The values of $\sigma$ for which this additional constraint is satisfied are then the eigenvalues describing the perturbations to the shocked fluid, and if their real part is positive (negative) the system is unstable (stable). The eigenvalues can be determined straightforwardly with a single-shooting method, i.e., by simply choosing a value of $\sigma$, integrating the solutions inward from the shock, and iterating on $\sigma$ until Equation \eqref{f1bc} is satisfied to a high level of tolerance. Because the eigenvalue equations are not Hermitian, the eigenvalues are complex and, in some cases, there exists a continuum of modes (see \citealt{Sanz2011, Coughlin2022}), but in general we expect there to be an eigenvalue with the largest real part that characterizes the global stability of the shocked fluid and the asymptotic time dependence of the system.
        
        \begin{figure}
            \centering 
            \includegraphics[width=\linewidth]{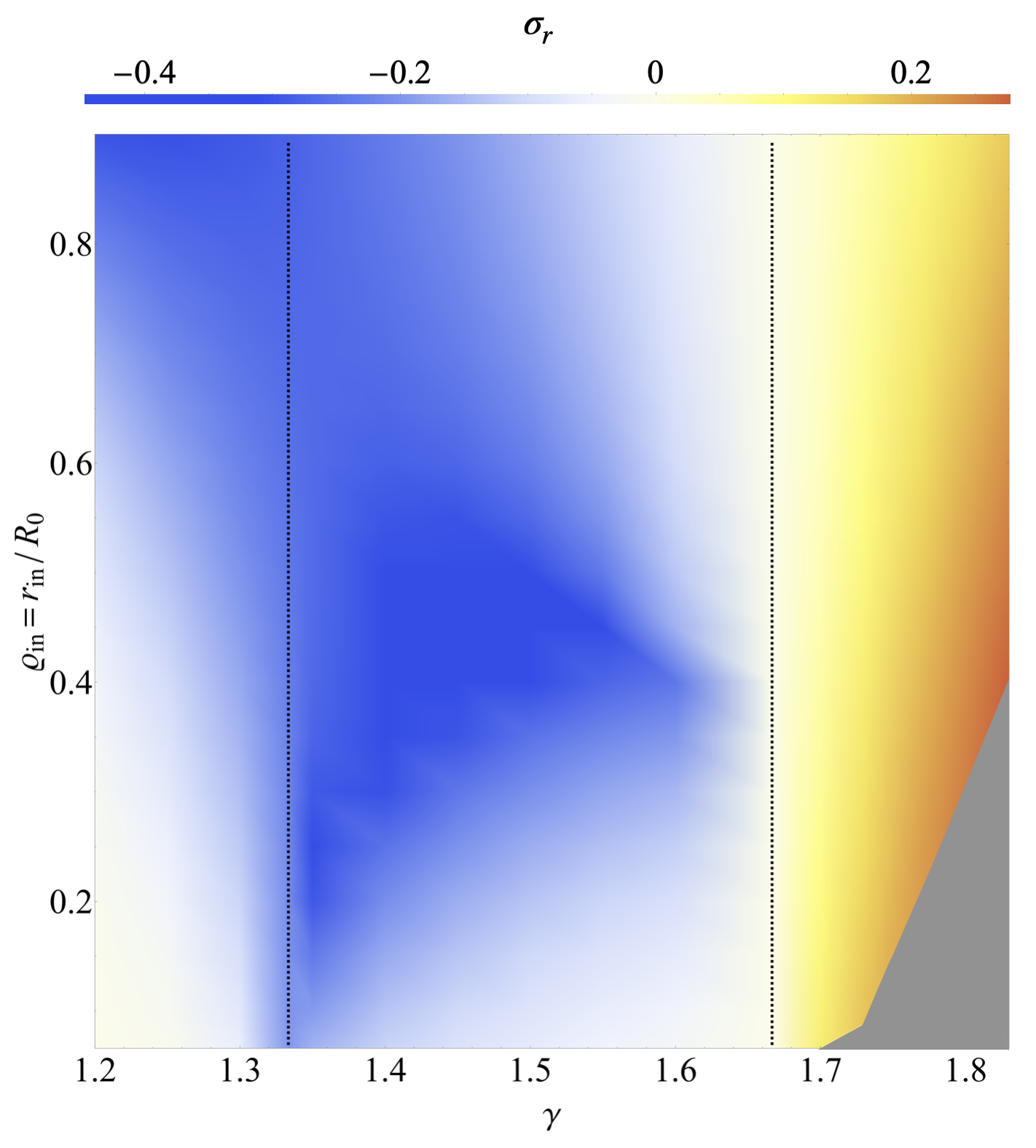}
            \caption{The real part of the most-positive (or least negative) eigenvalue, $\sigma_r$, as a function of $\gamma$ and the dimensionless inner radius relative to the unperturbed shock radius  $\varrho_{\rm in}=r_{\rm in}/R_0$. Regions to the right of $\gamma = 5/3$ have a positive real part of the eigenvalue, and are therefore unstable, in agreement with the arguments and conclusions in Section \ref{section:shock_heating}. The bottom-right region of the plot (in gray) is non-physical because a sonic point exists within the flow at radii larger than $\varrho_{\rm in}$, while the bottom-left region of the plot approaches a hydrostatic atmosphere (and is stable with purely imaginary eigenvalues). The vertical, dotted lines correspond to $\gamma = 4/3$ and $\gamma = 5/3$ and are included to demonstrate that the former (latter) is stable (unstable).} 
            \label{fig:sigma2}
        \end{figure}
        
    The two free variables are the adiabatic index $\gamma$ and the (dimensionless) inner radius $\varrho_{\rm in}$. For fixed $\gamma$, $\varrho_{\rm in}$ is equivalent to the density parameter $D$ in Section \ref{sec:shock_diverges}: by mass continuity $f_0(\varrho_{\rm in})=-1/(D\,\varrho_{\rm in}^{1/2})$, and the two are related by equation~(\ref{eq:rsh_gamma}). Figure \ref{fig:sigma2} shows the real part of the eigenvalue, i.e., we let $\sigma = \sigma_{\rm r}+i\sigma_{\rm i}$ with $\sigma_{\rm r}$ and $\sigma_{\rm i}$ real numbers, as a function of $\varrho_{\rm in}$ and $\gamma$. We see that for $\gamma < 5/3$, the real part of the eigenvalue is negative, implying that the solutions are stable. For $\gamma > 5/3$, the real part is positive, and hence the perturbations grow exponentially with time. For $\gamma = 5/3$, the solutions have $\sigma_{\rm r} \equiv 0$. The fact that $\sigma_{\rm r} = 0$ for $\gamma = 5/3$ can be derived analytically: because $f_0 = -\varrho^{-1/2}/4$ for this value of $\gamma$, the boundary condition on $\tilde{f}_1$ at the inner radius given by equation \eqref{f1bc} is simply $\tilde{f}_1(\varrho_{\rm in}) = 0$. It can then be trivially verified that $\tilde{f}_1 = \tilde{g}_1 = \tilde{h}_1 = \sigma \equiv 0$ solves the eigenvalue equations and the boundary conditions, i.e., Equations \eqref{contl} -- \eqref{bcl} and Equation \eqref{f1bc}. Furthermore, when $\gamma = 5/3$ the perturbation equations and boundary conditions depend only on $V$, such that it is the shock speed (and not just the position) that is constant in time (i.e., $\sigma = 0$ is a repeated root and general perturbations to the shock position grow linearly with time). Perturbations to the $\gamma = 5/3$ standing shock solutions are therefore unstable.

    The grayed-out region in the bottom right of Figure \ref{fig:sigma2} is non-physical because, and as noted above in the context of the self-similar solutions, there is a sonic point within the flow for $\gamma > 5/3$. For sufficiently small values of $\varrho_{\rm in}$, this sonic point is outside of the inner radius, and hence the boundary condition on the velocity cannot be satisfied -- the solutions simply do not exist at $\varrho_{\rm in}$. The bottom-left region appears to be approaching an eigenvalue of zero, which suggests that small values of $\varrho_{\rm in}$ and small values of $\gamma$ could also lead to instability. However, it is for this combination of parameters that the post-shock velocity becomes small -- both from the standpoint that the post-shock jump condition is $\propto (\gamma-1)/(\gamma+1)$ and because the self-similar velocity scales as $f_0 \propto \varrho^{(\gamma-1)^{-1}-2}$ near the origin (see Equation 22 in \citealt{Kundu2022}) -- relative to the sound speed, and hence the settling solutions effectively become a hydrostatic atmosphere as $\gamma \rightarrow 1$. In this limit the eigenvalues therefore become purely imaginary (the non-zero radial velocity of the background state is the origin of the non-Hermitian nature of the eigenvalue equations), i.e., the solutions stably oscillate. 
      
\subsection{Numerical simulations}
\label{sec:numerical}
    To assess the accuracy of the preceding stability analysis and to understand the nonlinear evolution of the instability when $\gamma = 5/3$, we performed one-dimensional hydrodynamical simulations of standing shocks. Specifically, we used a finite-volume method to integrate the Euler equations in spherical symmetry, with the intercell fluxes calculated from the exact solution to local Riemann problems (i.e., Godunov's method; \citealt{Godunov1959}). The timestep integrations use a second-order Runge-Kutta scheme and the spatial reconstruction is piecewise-linear with a minmod slope limiter, such that we achieve second-order accuracy in both space and time. 

    The simulations are initialized with near-pressureless infalling gas in a point-mass gravitational field, with velocity profile $v = -\sqrt{2/r}$ (so $GM = 1$), density profile $\rho = r^{-3/2}$, and pressure profile $P = 10^{-8}$. To mimic the presence of the inner surface (i.e., the surface of the central object implicitly responsible for generating the gravitational field, such that its density is much greater than that of the infalling fluid) and to simultaneously allow the gas to reach an equilibrium state that contains a shockwave, we impose a boundary condition at a radius $r_{\rm in}$ that maintains a given fluid velocity $v_{\rm in}$ and pressure continuity. In particular, we populate the left guard cell with a fixed large density (in practice we choose $\rho = 10^4$), a fixed velocity $v_{\rm in}$, and maintain pressure continuity with the fluid cell at $r_{\rm in}$ (i.e., we impose outflow boundary conditions on the pressure; note that this set of boundary conditions is similar to, but distinct from, that imposed in \citet{Blondin2003}, and is motivated by the results in the previous subsection and Equation \ref{f1bc}). 

    In doing so, we generate a two-shock solution to the Riemann problem at the left-most interface of the domain, the properties of which depend on the velocity $v_{\rm in}$, and in principle this velocity is arbitrary. However, in order for the solution to come to an equilibrium that contains a shock within the domain, the speed of the right-propagating shock generated as a byproduct of this Riemann problem must be greater than zero; otherwise the gas will simply continue to flow off the domain unimpeded. In the strong-shock limit and taking the density of the left state to be much larger than that of the right state, the condition that the shock speed be greater than zero is (assuming that the inflowing gas is in pressureless freefall)
    \begin{equation}
        v_{\rm in} > -\frac{\gamma-1}{\gamma+1}\sqrt{\frac{2GM}{r_{\rm in}}}. \label{vinineq}
    \end{equation}
    Since a strong and standing shock decelerates the fluid to precisely this value immediately downstream, this is effectively a statement of the self-consistency of the setup -- adopting a value of $v_{\rm in}$ that violates this condition would simply not result in the formation of a shock in the first place. In terms of $D$, equation~(\ref{vinineq}) is $D>(\gamma+1)/(\gamma-1)$, the same condition as $R_{\rm sh}>r_{\rm in}$ in Section \ref{sec:shock_diverges}. Provided that $v_{\rm in}$ respects this inequality, a shock will form in the flow and propagate to a distance at which $v_{\rm in}$ equals the self-similar velocity for a given shock radius. That is, the asymptotic and standing shock radius $R_0$ is determined by 
    \begin{equation}
    v_{\rm in} = \sqrt{\frac{2GM}{R_0}}f_0\left(\frac{r_{\rm in}}{R_0}\right). \label{R0eq}   
    \end{equation}

\begin{figure}
    \includegraphics[width=0.51\textwidth]{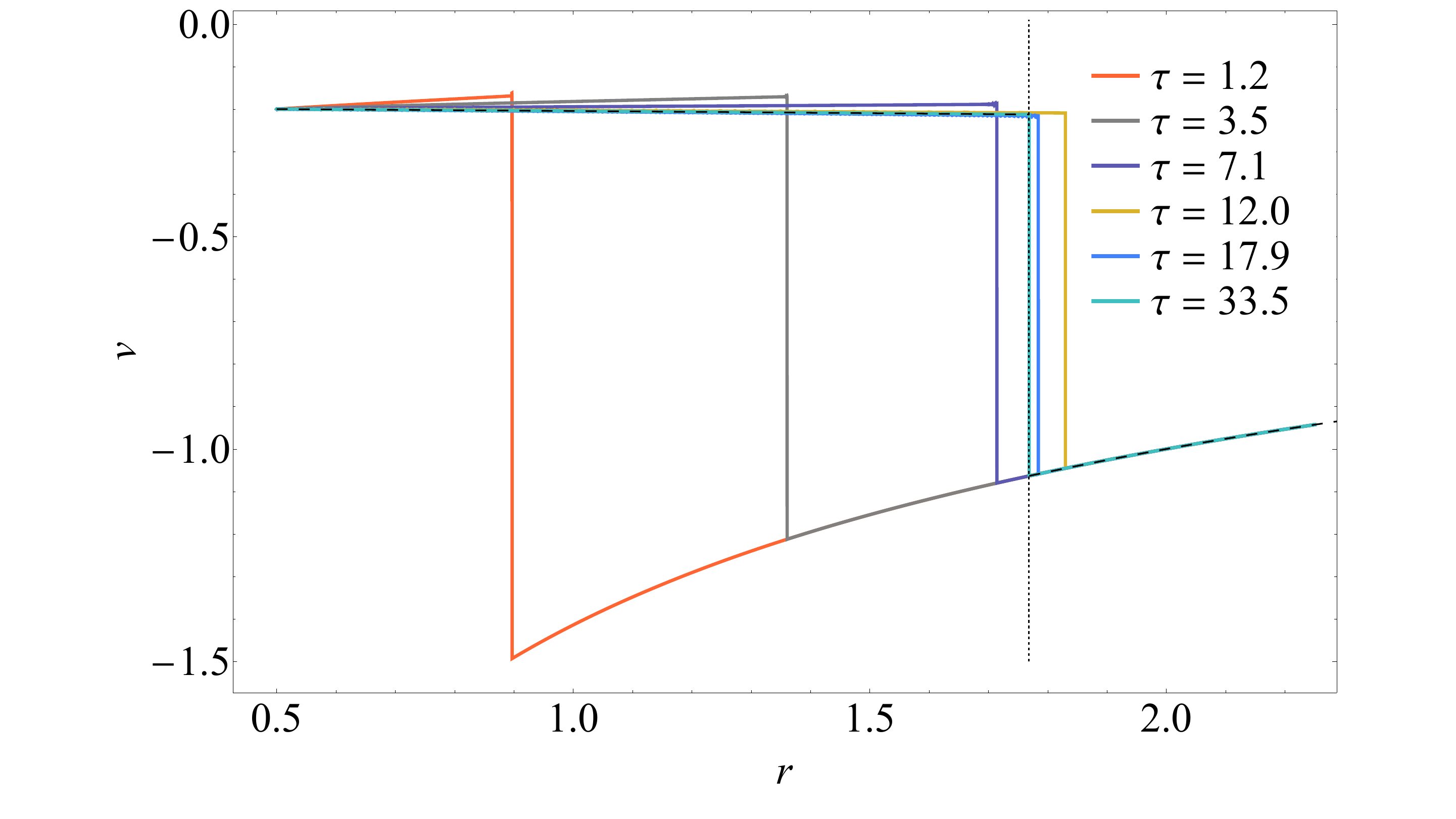}
    \caption{The velocity as a function of radius for $\gamma = 3/2$, $r_{\rm in} = 0.5$, $v_{\rm in} = -0.2$, and $GM = 1$ for the times in the legend. The vertical dotted line provides the asymptotic stalled shock radius as derived from equations \eqref{R0eq} and \eqref{eq:rsh_gamma32}, being $R_0 \simeq 1.7684$, while the dashed curve gives the self-similar solution with this value of $R_0$, which matches the numerical solution effectively exactly at sufficiently late times. }
    \label{fig:vofr_gamma1p5}
\end{figure}

    We first analyze a case that should be stable according to the results in Section~\ref{sec:analytic}, and set $v_{\rm in}=-0.2$, $r_{\rm in}=0.5$, and $\gamma=3/2$, for which $D=\sqrt{2GM/r_{\rm in}}/|v_{\rm in}|=10$. For $\gamma=3/2$, equation~(\ref{eq:rsh_gamma}) becomes
    \begin{equation} 
    \frac{R_{\rm sh}}{r_{\rm in}}=\left(\frac{24}{25}\right)^{4} \frac{(D/5)^{2}}{\left(1-D^{-2}\right)^{4}}, \label{eq:rsh_gamma32}
    \end{equation}
    which requires $D>5$ for $R_{\rm sh}>r_{\rm in}$ (eq.~\ref{vinineq}). With $D=10$ and $r_{\rm in}=0.5$, equation~(\ref{eq:rsh_gamma32}) gives $R_0=R_{\rm sh}\simeq1.7684$, in agreement with the numerical solution of equation~(\ref{R0eq}) for $f_0$.  We use outflow boundary conditions at a radius of $r = 5$, where the density and velocity of the guard cell are set by the freefall solution and the pressure is maintained at the floor value of $10^{-8}$. We adopted a resolution of $\Delta r = 5\times 10^{-5}$. Figure \ref{fig:vofr_gamma1p5} illustrates the velocity as a function of radius for the dimensionless times in the legend, where $\tau$ is defined in terms of the asymptotic standing shock radius $R_0$, i.e., $\tau = \sqrt{2GM}t/R_0^{3/2}$ with $GM = 1$ and $R_0 = 1.7684$. The vertical, dotted line illustrates the radius $R_0$, while the dashed curve gives the self-similar solution assuming a stalled shock radius $R_0$; by a time of $\tau = 33.5$ the solution has settled to the self-similar one.

\begin{figure*}
    \includegraphics[width=0.495\textwidth]{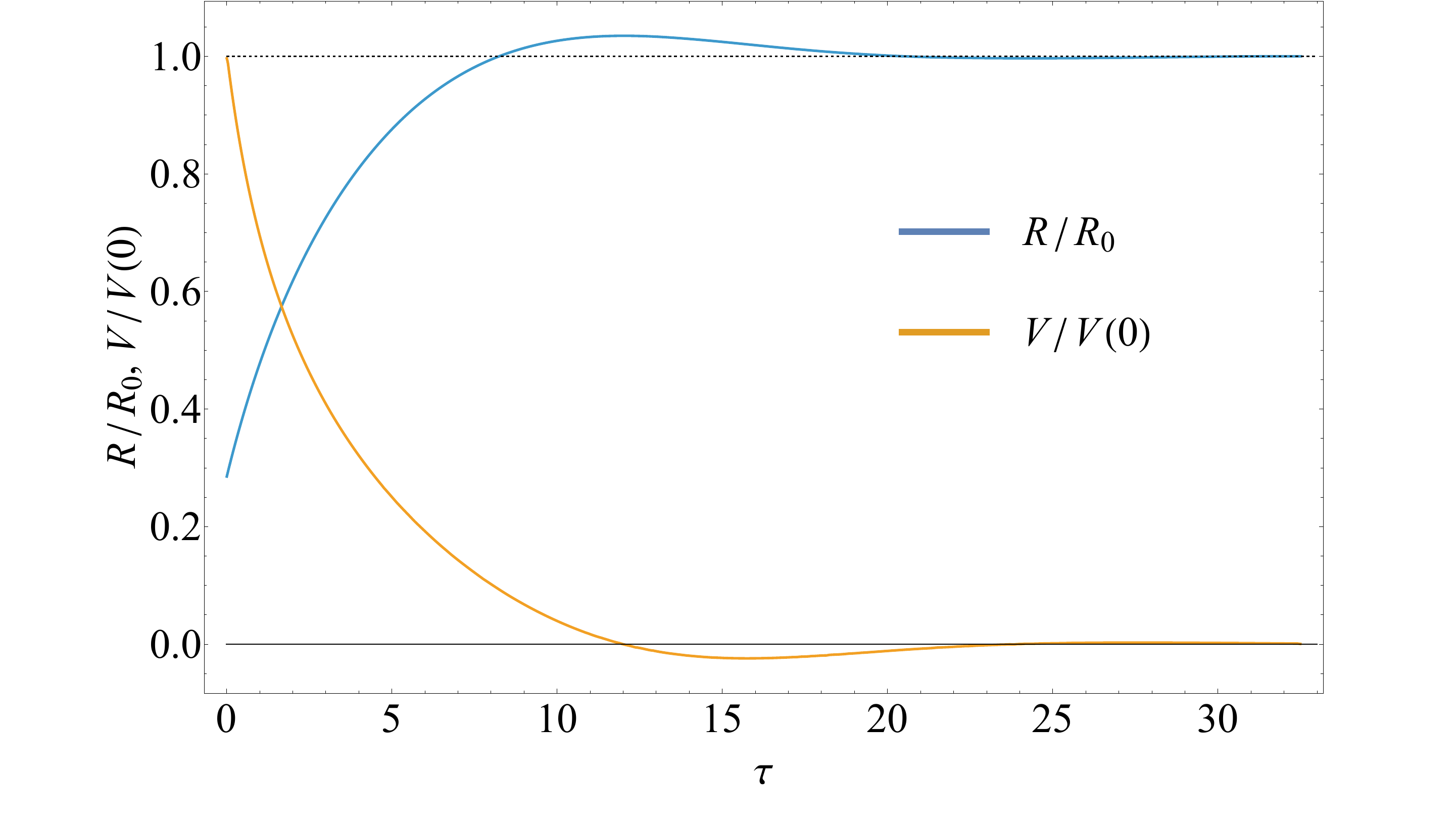}
      \includegraphics[width=0.495\textwidth]{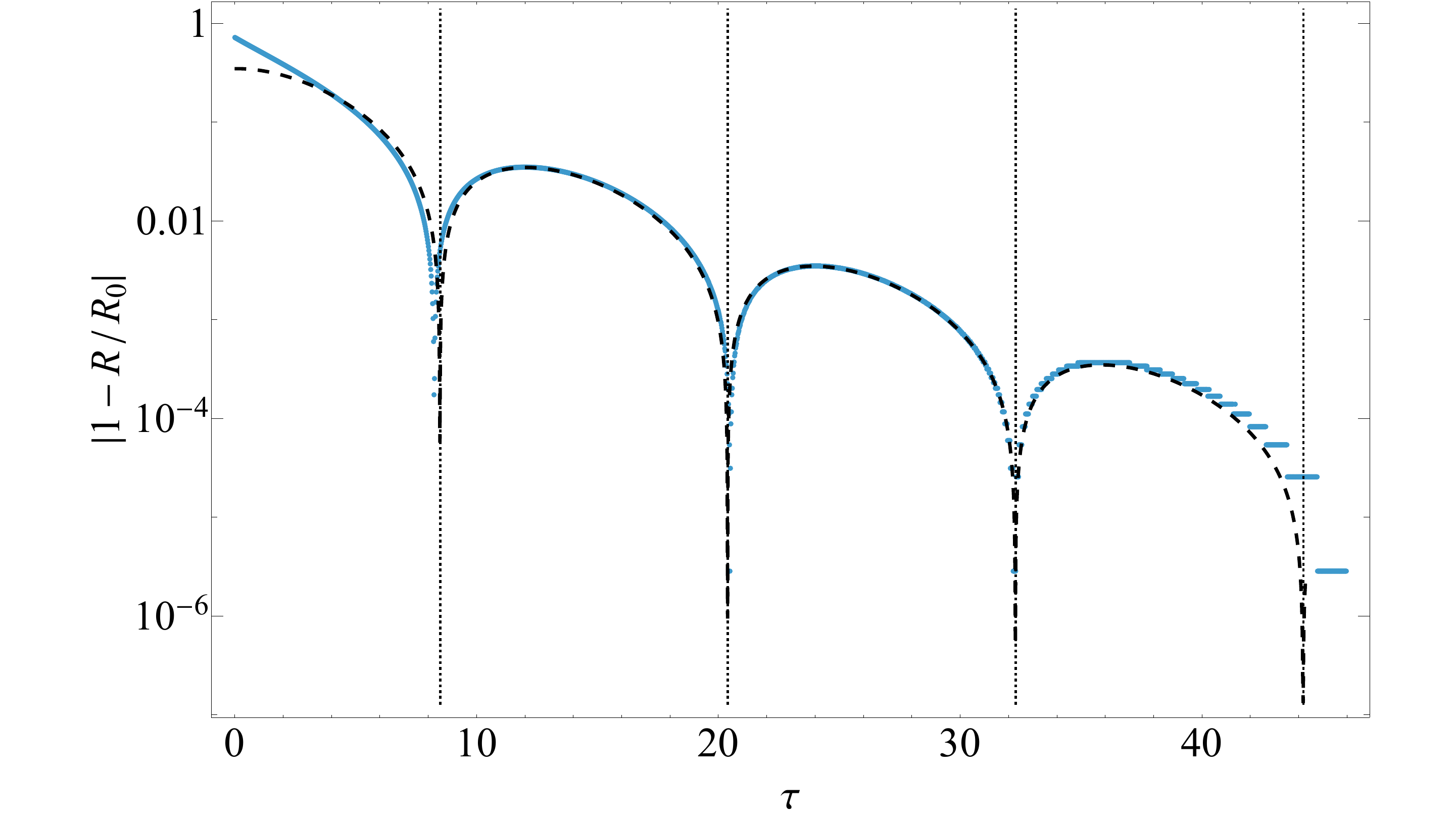}
    \caption{Left: the shock radius relative to the equilibrium value (blue) and the shock velocity relative to its value at $\tau = 0$ (orange) as a function of $\tau$ for the same parameters as Figure \ref{fig:vofr_gamma1p5}. Right: the modulus of the relative difference between the numerically obtained shock position and the equilibrium value as a function of $\tau$. The dashed curve is $\propto e^{\sigma\tau}$ with $\sigma = -0.193+0.264i$, which is the eigenvalue appropriate to this setup that has the largest real part (and is thus the most slowly decaying), while the vertical dotted lines are evenly spaced at the predicted half period of $\pi/0.264 = 11.9$.}
    \label{fig:R_of_tau_g1p5}
\end{figure*}

    It can be seen from Figure \ref{fig:vofr_gamma1p5} that the shock initially propagates to larger radii but overshoots the equilibrium value before matching onto it. To demonstrate this behavior directly, the left panel of Figure \ref{fig:R_of_tau_g1p5} shows $R(\tau) / R_0$ (blue curve) and $V(\tau)/V(\tau = 0)$ (orange curve), which highlights that, at a time of $\tau \sim 10$, the shock radius reaches a relative maximum of $\simeq 1.83$, which is $\sim 3.5\%$ larger than the equilibrium value of $\sim 1.77$. The shock radius then corrects and moves to smaller radii, but undershoots the equilibrium by a small amount (at a time of $\tau \sim 25$) before converging on $R_0$. This behavior suggests that the largest eigenvalue characterizing the perturbations to the shock position for this set of parameters is complex, i.e., the most slowly decaying mode has a non-zero imaginary part. We find that this is indeed the case: for $\varrho_{\rm in} = r_{\rm in}/R_0 = 0.5/1.7684 \simeq 0.283$ and $\gamma = 3/2$, the largest eigenvalue is given by $\sigma \simeq -0.193+0.264 i$ and the system is thus stable and oscillating with a half-period of $\pi/0.264 \simeq 11.9$. The right panel of Figure \ref{fig:R_of_tau_g1p5} compares this predicted behavior with the relative difference between the shock position and the equilibrium value, where the blue curve is from the numerical simulation, the black-dashed curve is $\propto e^{\sigma \tau}$ (the normalization and phase were chosen by-eye to align with the numerical solution\footnote{In principle and as described in \citet{Coughlin2022}, these values could be determined by treating the differences between the numerical velocity, pressure, and density profiles and the self-similar solutions as driving terms at some initial time; we opt not to follow this route as it is not immediately relevant to our goals here.}), and the vertical dotted lines are evenly spaced at the half period of $11.9$. The predicted temporal scaling of the perturbations is in excellent agreement with the results of the numerical calculation until the magnitude of the perturbation to the shock position is comparable to the size of an individual grid cell. 

\begin{figure*}
 \hspace{-.15in}   \includegraphics[width=0.55\textwidth]{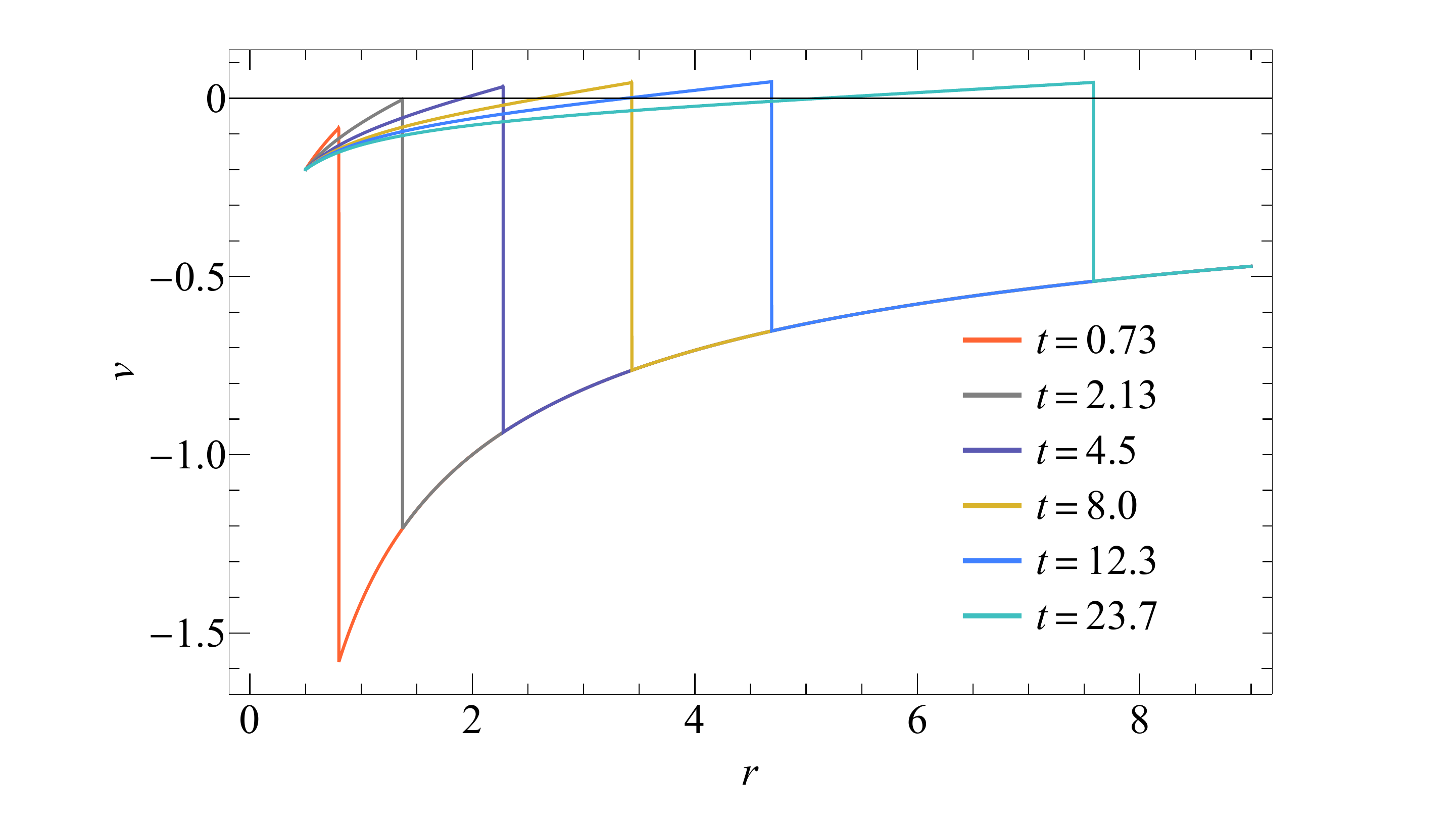}
 \hspace{-.15in}
        \includegraphics[width=0.55\textwidth]{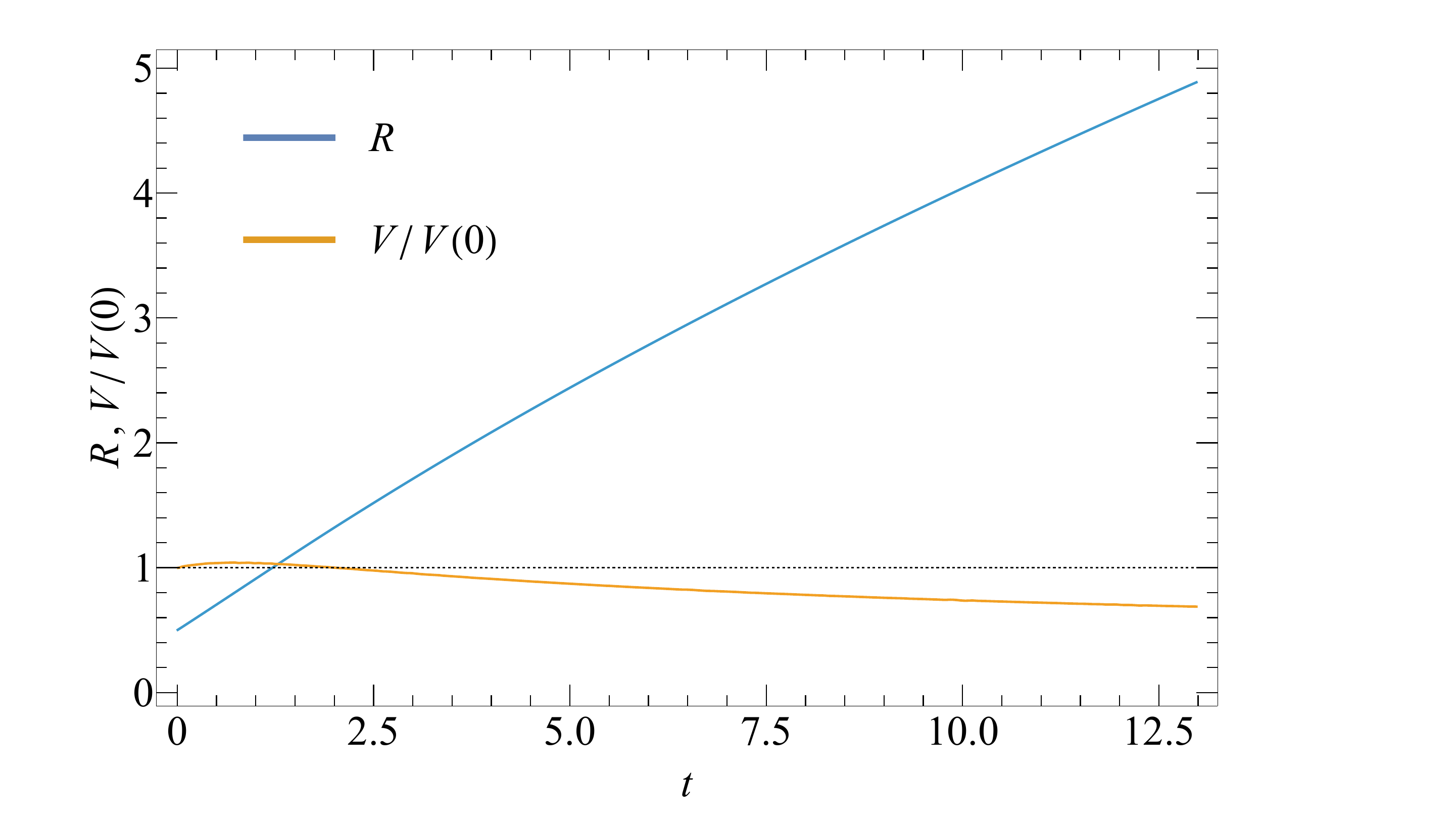}
    \caption{Left: the velocity as a function of radius for the same setup as Figure \ref{fig:vofr_gamma1p5} but with $\gamma = 5/3$, showing that -- in contrast to the case with $\gamma = 3/2$ -- the shock radius increases monotonically with time, 
    quickly generating a positive post-shock fluid velocity. Right: the shock position and velocity, each as a function of time, for the setup shown in the left panel, also illustrating that the shock does not approach a stable equilibrium (and leaves the grid at $r = 20$ by a time of $\sim 90$).}
    \label{fig:vofr_g53}
\end{figure*}

    The left panel of Figure \ref{fig:vofr_g53} is analogous to Figure \ref{fig:vofr_gamma1p5}, but with $\gamma = 5/3$ (and everything else physically the same; numerically we set the outer radius to 20 and the resolution is $\Delta r = 2\times 10^{-4}$). Instead of approaching a constant value, the shock radius increases steadily with time, with the post-shock velocity quickly becoming positive. The right panel of this figure, analogously to the left panel of Figure \ref{fig:R_of_tau_g1p5}, depicts the shock position and velocity (relative to its value at $t = 0$) as a function of time. Unlike the case with $\gamma = 3/2$, the shock recedes indefinitely from the origin and moves off the grid (at $r = 20$) by a time of $\sim 90$. This result agrees with the conclusions of Section \ref{sec:shock_diverges}, namely that the shock radius diverges as $\gamma\rightarrow5/3$. Equivalently, for $\gamma=5/3$ the matching condition $f_0(\varrho_{\rm in})=-1/(D\,\varrho_{\rm in}^{1/2})$ with $f_0=-\varrho^{-1/2}/4$ reduces to $D=4$, independent of $R_0$. For $D\neq4$ there is no equilibrium shock radius, and for $D=4$ every $R_0$ is an equilibrium, which is the neutral ($\sigma=0$) mode of Section \ref{sec:analytic}. Equation~(\ref{vinineq}) at $\gamma=5/3$ requires $D>4$, so the shock runs away, as in Figure \ref{fig:vofr_g53}.

    In addition to the antesonic condition arguments from Figure \ref{fig:gamma} and Section \ref{section:shock_heating}, the stability analysis, and the numerical results in this section, an independent (at least seemingly) argument for the instability of the $\gamma \ge 5/3$ solutions can be drawn from equation \eqref{R0eq}, which determines the asymptotic radius of the shock $R_0$ as a function of the velocity imposed at the inner surface $r_{\rm in}$. Immediately behind the shock the fluid velocity is $-(\gamma-1)/(\gamma+1)\sqrt{2GM/R_0}$, and since $v_{\rm in}$ must satisfy equation~\eqref{vinineq}, a finite value of $R_0$ is recovered only if $|\sqrt{2GM/R_0}\,f_0|$ grows more slowly toward the origin than $(\gamma-1)/(\gamma+1)\sqrt{2GM/r}$. Equivalently, because $|v|/v_{\rm ff}(r) = 1/D(r)$ (eq.~\ref{eq:bigD}), the local density parameter must increase inward from its post-shock value $(\gamma+1)/(\gamma-1)$, so that the imposed value $D(r_{\rm in}) = D$ is reached at a single radius. This is the case for $\gamma < 5/3$. However, for $\gamma = 5/3$, the velocity profile is exactly $v = -(\gamma-1)/(\gamma+1)\sqrt{2GM/r}$ for every $R_0$, so that $D(r) = 4$ everywhere and equation~\eqref{R0eq} cannot select a shock radius, while for $\gamma > 5/3$, $f_0$ accelerates toward the origin in a super-freefall manner and $D(r)$ decreases inward. Therefore, the shock cannot come to a stable equilibrium with zero shock velocity for $\gamma \ge 5/3$, and must propagate to indefinitely larger radii.
    
        \section{Summary and Conclusions}
            \label{section:conclusion}

        We conduct a general analysis of shock-bounded subsonic accretion flows onto a central object. We show that this system is unstable if the adiabatic index of the flow satisfies $\gamma\ge5/3$. This finding is a consequence of the inevitability of strong shock heating (eq.~\ref{eq:postshock}) combined with a physical maximum on the post-shock thermal content of the medium required to satisfy the time-steady Euler equations (the ``antesonic" limit; eq.~\ref{eq:antepoly}). We confirm this result using a global stability analysis in Section \ref{sec:analytic}, alongside high-resolution (and high-order) one-dimensional hydrodynamical simulations in Section \ref{sec:numerical}. This result may be relevant for accretion shocks formed during star, galaxy, and planet formation, where the infalling gas may be described by an equation of state with $\gamma = 5/3$.
        
        For $\gamma<5/3$, we show that shock heating alone is insufficient to de-stabilize the accretion flow because the thermal content of the post-shock matter is less than the critical antesonic value: $\xi_{\rm sh}<\xi_{\rm ante}$ (eqs.~\ref{eq:antepoly} and \ref{eq:postshock}). This gives rise to the concept of an ``antesonic deficit,''  the difference between the critical value and the shock heated value (eq.~\ref{eq:defecit}). Alternatively, we can write down the ratio between the value from shock heating alone and the critical value for explosion (eq.~\ref{ante_ratio}). For the problem of core-collapse supernovae with $\gamma\simeq4/3$, $\sqrt{\xi_{\rm sh}/\xi_{\rm ante}}=2^{5/2}/7\simeq0.808$ (Fig.~\ref{fig:gamma}). That is, the post-shock value of $c_s/v_{\rm esc}$ must be raised by about $7/2^{5/2}-1\simeq24$\,\% to initiate explosion. With nuclear dissociation (Section \ref{section:dissociation}; Fig.~\ref{fig:xish_xiante_delta}), $\sqrt{\xi_{\rm sh}/\xi_{\rm ante}}\simeq0.6$ (Fig.~\ref{fig:xish_xiante_delta}; eq.~\ref{eq:delta}). We forward this fact as an explanation for why core-collapse supernova simulations are near-explosion, and why relatively small changes in the physics can change the qualitative outcome: shock heating provides of order the heating for explosion, but not quite. 

        A way to contextualize these results is in terms of the ``coronal condition" or ``escape temperature" for supernova explosion, as discussed in \cite{Burrows1995}. It is intuitive that if the post-shock medium becomes hot {\it enough} it should expand into an explosion, and it is natural to define a local escape temperature to quantify that transition: explosion is initiated when the thermal content of the matter is of order the gravitational binding energy. It is equally intuitive that in the absence of strong radiative losses, shock heating for a medium infalling at the local escape speed should produce a thermal gas with specific internal energy of order the escape speed squared. The analysis here puts our intuition for disruption of time-steady shock-bounded accretion flows on firmer footing.  
        
        Although apparently general for the model problem presented here, our findings are limited and should be interpreted with  caveats. In particular, we considered only spherical flow, which neglects time-dependent instabilities like the vortical-acoustic or standing accretion shock instability \citep{Foglizzo2002,Blondin2003,Foglizzo2007} or convection \citep{Murphy2011,Murphy2013,Fernandez2015}, which will change the thermal and dynamical state of the post-shock gas. Additionally, throughout this paper we neglect all explicit sources of heating and cooling, we neglect the thermal pressure of the infalling medium, we assume strong shocks, and we have not considered the back-reaction of partial dissociation on the shock dynamics \citep{Fernandez2009a,Fernandez2009b}.

        General relativistic effects are also relevant to core-collapse events that border on failure, i.e., when the standing shock is pushed (or recedes) to small enough radii that strong-gravity corrections become non-negligible. Relativistic gravity leads to an effective softening of the equation of state, which arises primarily from the fact that the gravitational mass is augmented by the thermal content of the gas. While this effect is important for destabilizing white dwarfs as they near the Chandrasekhar limit, the results presented here -- that smaller adiabatic indices are more stable -- suggest that GR makes an explosion \emph{more difficult} to achieve as relativistic effects become important. This conclusion is substantiated by \citet{Kundu2022}, who generalized the Newtonian standing accretion shock solutions to the Schwarzschild metric, and in particular the right panel of their Figure 4, which demonstrates that solutions with $\gamma > 3/2$ still settle for radii that approach the horizon radius. Thus, we suppose that sufficiently relativistic flows will be able to satisfy Equation \eqref{R0eq} for a given and imposed infall speed at the inner surface (e.g., the neutron star), enabling the shock to reach equilibrium. However, the eigenvalues characterizing the stability of the flow could display a richer structure, with unstable regions of parameter space that are absent from our Newtonian analysis. We leave an exploration of these effects and those listed above for future work.

    \section*{Acknowledgements}
        MJR and TAT thank Davide Radice, Bernhard M\"uller, Sean Couch, and Ondrej Pejcha for helpful conversations. TAT acknowledges support from a Simons Foundation Fellowship and an IBM Einstein Fellowship from the Institute for Advanced Study, Princeton, where initial thoughts for this project germinated.  TAT and MJR also acknowledge partial support from the now-completed NASA grant 80NSSC20K0531. ERC acknowledges support from NASA through the Astrophysics Theory Program, grant 80NSSC24K0897.
        
        The research presented in this paper made use of the python libraries \textsc{Matplotlib} \citep{Hunter2007}, \textsc{Numpy} \citep{vanderWalt2011}, and \textsc{SciPy} \citep{Virtanen2020}.  It also makes use of \textsc{yt-project} \citep{Turk2011}.

\section*{AI Disclosure Statement}
        This paper was formulated and written by the authors. Claude (Opus 5.5) was used by TAT to do line-by-line checks of the entire document, including the equations and derivations, and suggested changes for clarity of presentation. Claude 5.5 was also used by TAT to produce two Python plotting scripts. The authors take full responsibility for all results presented herein.
    
\bibliography{antesonic}{}
\bibliographystyle{aasjournalv7}

    \label{lastpage}
\end{document}